\documentclass[aps,prl,reprint,amsmath,amssymb,longbibliography,floatfix]{revtex4-2}
\ifdefined\pdfminorversion\pdfminorversion=7\relax\fi
\usepackage{graphicx}
\usepackage[hidelinks]{hyperref}
\hypersetup{pdftitle={Electron Double-Slit Interference in a Single Transit},
            pdfauthor={Ju Gao and Fang Shen}}
\graphicspath{{figures/}}
\newcommand{\ii}{\mathrm i}
\newcommand{\dd}{\mathrm d}
\begin{document}
\title{Electron Double-Slit Interference in a Single Transit}
\author{Ju Gao}
\email{jugao@illinois.edu}

\author{Fang Shen}

\affiliation{Department of Electrical and Computer Engineering,
University of Illinois Urbana-Champaign,
Urbana, Illinois 61801, USA}

\date{\today}

\begin{abstract}
Can the double-slit interference of one electron wavepacket be imaged in a single exposure? A single electron wavepacket propagating through both slits produces interference in the conserved Dirac current, and the spatial modulation survives integration over the full electron passage. In the wave-entity picture, this is a spatial structure of the electron itself. We propose to test whether it is retained in energy deposition through phase-controlled cathodoluminescence imaging. Localized impacts and spatially distributed deposition can give the same accumulated image but different spatial records within one exposure. For $30\,\mathrm{keV}$ electrons, the distributed-deposition benchmark predicts two-fringe resolution rates of 12.9\% and 18.0\% per single-electron input at relative slit phases $0$ and $\pi$, respectively. At 30 gates/s and a mean incident occupancy of 0.003, acquiring 250 expected two-fringe-resolved exposures at each phase requires 10.3 hours of live acquisition, excluding calibration. A complementary no-slit test examines whether the deposition extent follows the prepared wavepacket width.
\end{abstract}

\maketitle

\textit{Introduction.---}
From Young's optical experiments to J\"onsson's electron
diffraction experiments, the double slit has shown how
aperture geometry shapes the interference of the transmitted
waves~\cite{Young,jonsson1961elektroneninterferenzen}.
Electron biprism and double-slit experiments showed how fringes
build up from successive localized impacts~\cite{tonomura1989demonstration,Bach}.
The accumulated pattern leaves open how energy is transferred
within a single passage. Remez \textit{et al.}\ found agreement
with a localized interaction in their Smith--Purcell radiation
geometry~\cite{Remez}. Here we examine terminal energy deposition:
can the interference fringes be imaged during one electron passage?

In Dirac theory~\cite{Dirac1928}, the amplitudes transmitted through
both slits interfere in the conserved current of one prepared
electron wavepacket. The wave-entity (WE) interpretation describes
this current as the charge flow of a spatially extended electron
\cite{GaoEvanescent2024,GaoAB2026}. We show that the interference
survives time integration over the full passage. In the WE picture,
the resulting fringe fluence describes a spatial structure of one
electron before detection. Whether this structure is retained in
the energy deposited by that electron is a physical question open
to experiment.

Two distinct physical processes enter the test. For a specified
incident wavepacket, its propagation, current and fluence are
determined by the Dirac equation. The experimental electron
source and detector, by contrast, involve ensembles of emission,
excitation and photon-registration events. We treat electron-number
statistics in the pulsed source and photon-count statistics in the
detector separately from the deterministic Dirac evolution.
These statistics characterize preparation and readout, not the
origin of the interference term in the current.

We use cathodoluminescence to examine whether the spatial extent
and coherent structure of the incident electron are retained in
energy deposition. With both slits open, we test whether two
successive fringe peaks and their intervening valley register in
one exposure at positions prescribed by the relative slit phase.
With the mask removed, we test whether the spatial extent of the
light distribution in one exposure follows the prepared wavepacket
width. Both measurements probe the spatially extended electron
picture through the interaction of one electron with matter.

\smallskip

\textit{Single-transit interference in the Dirac current.---}
The mask lies at $z=0$ and the endpoint at $z=L$. The slits
have width $a$, centers $x=\pm d/2$, and extend along $y$.
We use a positive-energy incident Dirac wavepacket with Gaussian
transverse illumination of nominal rms width $\sigma_x$, upper
Pauli spinor polarized along $+z$, and incident number flux
normalized to unity over one passage (Appendix~\ref{app:prop}).

The thin mask transmits $W_+(x)+e^{\ii\delta(E)}W_-(x)$,
where $W_\pm=\Theta(a/2-|x\mp d/2|)$ and $\delta(E)$
is the relative slit phase. The aperture-filtered spinors
$\chi_{\pm,E}=W_\pm\psi_{{\rm in},E}$ have disjoint supports,
\begin{equation}
\langle\chi_{+,E}|\chi_{-,E}\rangle=0 .
\label{eq:slit_orthogonality}
\end{equation}
Their combined norm is phase independent. Projecting each
onto forward positive-energy modes and propagating to the
endpoint gives $\psi_\pm(x,L;E)$ (Appendix~\ref{app:prop}).
The thin-mask model neglects material scattering~\cite{Frabboni2015}
and evanescent fields. The endpoint wavepacket is
\begin{equation}
\begin{aligned}
\Psi_\delta(x,L,\tau)
&=\int_{mc^2}^{\infty}\dd E\,e^{-\ii E\tau/\hbar}\\
&\quad\times[\psi_+(x,L;E)+e^{\ii\delta(E)}\psi_-(x,L;E)].
\end{aligned}
\label{eq:packet}
\end{equation}
For $\delta(E)\simeq\delta$ across the bandwidth,
$\Psi_\delta=\Psi_++e^{\ii\delta}\Psi_-$. The two
amplitudes are coherent components of the same electron
wavepacket.

The conserved Dirac current is
\begin{equation}
J^\mu_\delta=q_ec\,\bar\Psi_\delta\gamma^\mu\Psi_\delta,
\qquad \partial_\mu J^\mu_\delta=0,
\label{eq:current}
\end{equation}
where $q_e=-e$ and $\bar\Psi_\delta=\Psi_\delta^\dagger\gamma^0$.
Writing $A^\mu=(I_4,\boldsymbol\alpha)$ gives
\begin{align}
J^\mu_\delta&=J^\mu_++J^\mu_-+
2q_ec\,\operatorname{Re}\!\left[e^{\ii\delta}\mathcal C^\mu\right],
\label{eq:cross}\\
J^\mu_\pm&=q_ec\Psi_\pm^\dagger A^\mu\Psi_\pm,\qquad
\mathcal C^\mu=\Psi_+^\dagger A^\mu\Psi_- .\nonumber
\end{align}
For the normal component $A^z=\alpha_z$. In the narrowband
Fraunhofer limit with approximately uniform and equal slit
illumination (Appendix~\ref{app:prop}),
\begin{equation}
\begin{aligned}
J^z_\delta(x,L,\tau)
&\simeq J_0(\tau)
\operatorname{sinc}^2\!\left(\frac{\pi ax}{\lambda_0 L}\right)\\
&\quad\times
\left[1+\cos\!\left(\frac{2\pi x}{P}+\delta\right)\right],
\end{aligned}
\label{eq:fraunhofer_current}
\end{equation}
where $P=\lambda_0 L/d$ is the fringe period,
$\lambda_0$ is the central wavelength,
$\operatorname{sinc}(u)=\sin(u)/u$, and
$J_0(\tau)=2q_ec\,B^\dagger(\tau)\alpha_z B(\tau)$
for common spinor amplitude $B(\tau)$.

The slit width sets the envelope, the separation sets the
fringe period, and a $\pi$ phase step shifts the modulation
by $P/2$ within the envelope. The geometry and phase carried
by the overlapping spinors thus appear as fringes in the
normal Dirac current of one electron wavepacket.

\smallskip

\textit{Time-integrated fringe fluence at the endpoint.---}
Integrating the normal current over the full passage and along
the slit direction gives the transverse electron-number fluence,
\begin{equation}
F_z(x;\delta)=\frac{1}{q_e}
\int_{-\infty}^{\infty}\dd\tau\int\dd y\,
J^z_\delta(x,y,L,\tau).
\label{eq:fluence}
\end{equation}
The time integral pairs equal-energy amplitudes through
$2\pi\hbar\delta_{\rm D}(E-E')$. Writing
$\psi_{\delta,E}=\psi_++e^{\ii\delta(E)}\psi_-$, we obtain
\begin{align}
F_z(x;\delta)&=\int_{mc^2}^\infty\dd E\,f_E(x;\delta),\label{eq:spectral}\\
f_E(x;\delta)&=2\pi\hbar c\int\dd y\,
\psi_{\delta,E}^\dagger\alpha_z\psi_{\delta,E}.\nonumber
\end{align}
Time integration removes cross terms between unequal energies
but retains the interference of the two slit amplitudes at
each energy, with their relative phase.
The incident fluence in strip $\Omega_j$ is
$F_j(\delta)=\int_{\Omega_j}\dd x\,F_z(x;\delta)$.
The full-plane integral $T=\int\dd x\,F_z$ is the transmitted
fraction per incident electron. The relative slit phase redistributes
the fluence without changing $T$ in the paraxial aperture
model. Forward-mode projection can alter the overlap; the
projected flux is phase independent to the reported numerical
precision for the geometry below (Appendix~\ref{app:fluence}
and Ref.~\cite{SM}).

At each energy $E$, the kinetic-energy flux is the number
flux weighted by $E-mc^2$. For a narrow band centered at
total energy $E_0$, the incident kinetic-energy fluence is
(Appendix~\ref{app:fluence})
\begin{equation}
\mathcal F_{\rm kin}(x;\delta)=\int\dd E\,(E-mc^2)f_E(x;\delta)
\simeq E_{\rm kin}F_z(x;\delta),
\label{eq:kinetic}
\end{equation}
where $E_{\rm kin}=E_0-mc^2$.

The spatial fringes thus survive integration of both the number
and kinetic-energy fluxes over one transit, without averaging
over successive electron passages. In the WE picture, they
represent a spatial structure of the charge and energy flow of
one electron. The incident kinetic-energy fluence is therefore
the relevant prediction for a detector that collects light over
the full passage, without resolving the instantaneous current.

\smallskip

\textit{Endpoint fringe benchmark.---}
For the detector benchmark, we calculate the endpoint fluence
at a central kinetic energy of $30\,\mathrm{keV}$ using the
Gaussian illumination with
$\sigma_x=60\,\mathrm{nm}$. With slit width $a=48\,\mathrm{nm}$,
separation $d=120\,\mathrm{nm}$, and an effective propagation distance
$L=0.516\,\mathrm{m}$, the fringe period is $30\,\mu\mathrm{m}$
and the Gaussian-weighted aperture transmission is $T=0.387$.
The endpoint fluence is calculated with this illumination
(Appendix~\ref{app:fluence}), rather than the uniform-slit
reference of Eq.~\eqref{eq:fraunhofer_current}.

\begin{figure}[!t]
\centering
\includegraphics[width=\columnwidth]{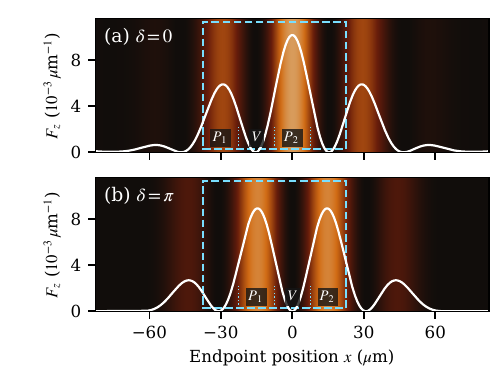}
\caption{Calculated endpoint single-electron number-fluence interference for $30\,\mathrm{keV}$ electrons. The white curve is superimposed
on the corresponding fringe map at (a) $\delta=0$ and
(b) $\delta=\pi$, with common spatial and intensity scales.
The dashed rectangle marks the fixed $60\,\mu\mathrm m$
window. The phase-specific peak ($P_1,P_2$) and valley ($V$)
strips are fixed in advance.}
\label{fig:image}
\end{figure}

Figure~\ref{fig:image} superimposes the transverse fluence
on its spatial fringe map for both phases. Within the same
$60\,\mu\mathrm m$ observation window, the peak centers
are approximately $-29.1$ and $0\,\mu\mathrm m$ at $\delta=0$,
and $-14.6$ and $14.6\,\mu\mathrm m$ at $\delta=\pi$.
The phase step displaces the modulation by about one
$15\,\mu\mathrm m$ sampling strip. The envelope makes the
first pair unequal in height and the second nearly equal.

We choose the window $-37.5\le x\le22.5\,\mu\mathrm m$
before acquisition to accommodate two successive fringe peaks
and their intervening valley at both phases, $0$ and $\pi$.

\smallskip

\textit{Endpoint fringe imaging by cathodoluminescence.---}
The incident kinetic-energy fluence in Eq.~\eqref{eq:kinetic}
provides a spatial prediction for one electron passage. Can
the electron transfer energy to separated regions of the screen
with this spatial structure? Cathodoluminescence offers a
physical means of probing this transfer through excitation
of the scintillator and subsequent light emission.

In the distributed-deposition benchmark, we assume that the screen absorbs the incident kinetic energy locally during one transit, with a spatial distribution given by the endpoint kinetic-energy fluence, \(\mathcal F_{\rm kin}(x;\delta)\). This deposition model is motivated by the WE picture, in which the electron's kinetic energy is carried and spatially distributed by its physical wave. A localized deposition of \(E_{\rm kin}\) yields a mean of \(Y\) detected photons, giving a linear conversion factor \(Y/E_{\rm kin}\). The mean photon count in strip \(\Omega_j\) is therefore
\begin{equation}
\begin{aligned}
\mu_j(\delta)&=\frac{Y}{E_{\rm kin}}\int_{\Omega_j}\dd x\,
[G_{\rm CL}*\mathcal F_{\rm kin}](x;\delta).
\end{aligned}
\label{eq:light}
\end{equation}
Here $G_{\rm CL}$ is the normalized spatial response of the
screen and optics to a localized excitation. The localized-impact
reference instead assigns $E_{\rm kin}$ to a localized hit if
transmitted and zero endpoint deposition if blocked.

The single-transit mean light distribution in the
distributed-deposition benchmark can also be recovered
by averaging localized impacts over many electron
passages,
\begin{equation}
Y[G_{\rm CL}*F_z](x;\delta)
=T\int\dd x_0\,\frac{F_z(x_0;\delta)}{T}\,
Y G_{\rm CL}(x-x_0).
\label{eq:meanlight}
\end{equation}
The two models thus give the same ensemble mean but
different joint count distributions within individual exposures.
The spatial structure predicted for one electron can therefore
be tested by retaining the light record of each passage.

Ixquiac M\'endez \textit{et al.}\ reported a mean of 26
detected photons per $30\,\mathrm{keV}$ electron impact in
YAG:Ce; their energy-dependent fit suggests about 20 signal
photons after background subtraction~\cite{CL}. We use
$Y=26$ as an ideal yield benchmark and assume a Gaussian
response of rms width $2.3\,\mu\mathrm{m}$, distinct from
the reported localization resolution. This response retains
about 89\% of the modulation before strip integration.
Focused-beam scans must establish the actual within-frame
spread, yield and count correlations~\cite{Meuret,SM}.

Under the distributed-deposition benchmark, the transmitted fluence carries \(TE_{\rm kin}=11.6\,\mathrm{keV}\) to the endpoint per incident electron, corresponding to a mean of 10.1 detected photons at \(Y=26\). Table~\ref{tab:cl} gives the predicted counts in the four fixed transverse strips; at phases \(0\) and \(\pi\), respectively, 6.34 and 6.77 mean photons fall within the two-fringe window. The phase shift redistributes the predicted light yield among these strips, producing distinct phase-dependent two-fringe intensity profiles.

Thus, the predicted photon yield and spatial modulation establish a practical basis for imaging single-transit electron interference by cathodoluminescence (CL).
\begin{table}[!t]
\caption{Predicted photon counts, two-fringe resolution rates and acquisition benchmark. Mean counts use the ideal yield \(Y=26\), integrated along \(y\) (totals rounded independently). Resolution rates are conditional on one incident electron and include zero-count frames. Practical single-electron contributions are expressed as two-fringe-resolved exposures per million source gates (ppm); live acquisition times use a mean occupancy of \(\nu=0.003\), a gate rate of 30 gates/s and 250 expected resolved exposures per phase, excluding calibration.}
\label{tab:cl}
\begin{ruledtabular}
\begin{tabular}{lrr}
 & $\delta=0$ & $\delta=\pi$ \\
\hline
\multicolumn{3}{l}{Mean photons ($Y=26$); strip center ($\mu\mathrm m$)} \\
$-30$ & 1.79 & 0.51 \\
$-15$ & 0.72 & 2.73 \\
$0$   & 3.12 & 0.80 \\
$15$  & 0.72 & 2.73 \\
Mean total in window & 6.34 & 6.77 \\
\hline
\multicolumn{3}{l}{Two-fringe resolution rate (\%)} \\
Ideal, $Y=26$ & 27.6 & 36.6 \\
Ideal, $Y=19$ & 16.7 & 23.2 \\
Practical EMCCD & 12.9 & 18.0 \\
\hline
\multicolumn{3}{l}{Practical acquisition benchmark} \\
Single-electron resolved frames (ppm) & 386 & 538 \\
Live time for 250 resolved frames (h) & 6.0 & 4.3 \\
\end{tabular}
\end{ruledtabular}
\end{table}

\smallskip

\textit{Single-exposure fringe criterion.---}
Two successive peaks and their intervening valley provide the minimal fringe structure required for single-transit interference imaging.
A frame resolves two fringes if both prescribed peak strips
record at least two more photons than their intervening valley.
At phase zero the first three strips in Table~\ref{tab:cl}
are peak, valley, peak; at phase $\pi$ the last three are.
Microscopic scintillator excitation, light emission and photon
collection yield a statistical record of the deposited energy.

For one incident electron, the distributed-deposition benchmark
models photon registration by independent Poisson counts in
the scoring strips, with means given by Eq.~\eqref{eq:light}.
Writing $w_\mu(n)=e^{-\mu}\mu^n/n!$ and
$Q_\mu(m)=\sum_{n=m}^{\infty}w_\mu(n)$, the resolution rate is
\begin{equation}
P_2(\delta)=\sum_{n=0}^{\infty}w_{\mu_V}(n)
Q_{\mu_{P_1}}(n+2)Q_{\mu_{P_2}}(n+2).
\label{eq:pass}
\end{equation}
The resolution rate measures the fraction of one-electron
inputs that yield a resolved detector record under the assumed
photon-registration model, not the fraction of wavepackets that interfere.

\begin{figure}[!t]
\centering
\includegraphics[width=\columnwidth]{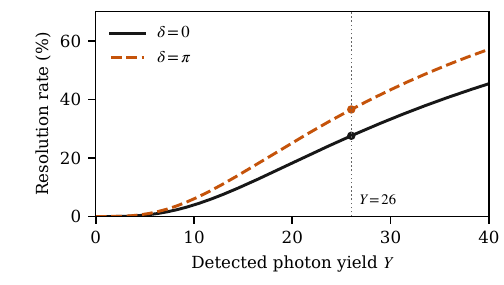}
\caption{Predicted two-fringe resolution rates versus photon
yield $Y$, conditional on one incident electron, in the fixed
window of Fig.~\ref{fig:image}. The dotted line marks $Y=26$.}

\label{fig:pass}
\end{figure}

At $Y=26$, the ideal two-fringe resolution rates are 27.6\%
and 36.6\% at phases $0$ and $\pi$, respectively
(Table~\ref{tab:cl}). Applying the scoring positions of either
phase to exposures at the other phase gives rates below
0.14\%~\cite{SM}. Both comparisons retain zero-count exposures. Figure~\ref{fig:pass} shows the yield dependence. These results show that, under the assumed photon-counting model, the two-fringe interference structure of a single electron transit can be resolved in individual exposures at quantifiable and appreciable rates. Three-fringe resolution over a wider field provides additional corroboration at a lower rate~\cite{SM}.

\begin{figure}[!t]
\centering
\includegraphics[width=\columnwidth]{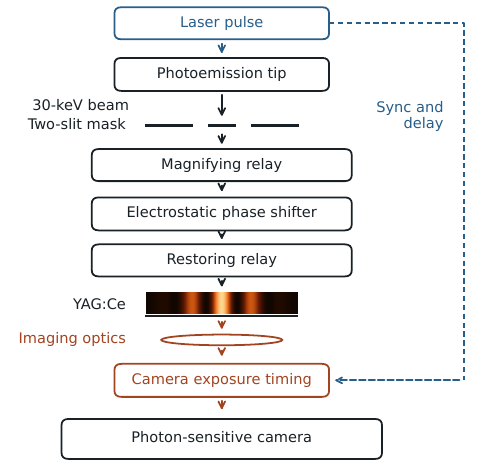}
\caption{Proposed setup. The laser both drives sparse photoemission
and supplies the timing reference for the camera exposure. A phase
shifter at a magnified image of the slit plane controls the relative
phase. A relay restores the effective aperture geometry before
propagation to the YAG:Ce screen. High-numerical-aperture optics image
the screen onto a photon-sensitive camera.}
\label{fig:cl_setup}
\end{figure}

\textit{Practical imaging and acquisition.---}
Practical single-transit imaging requires dominant
single-electron emission among occupied source gates and
sufficient photon registration to resolve the fringe structure.
The proposed setup (Fig.~\ref{fig:cl_setup}) uses a
laser-triggered photoemission tip~\cite{Hommelhoff2006},
synchronized camera acquisition~\cite{Sabot2024}, and
electrostatic control of the relative slit phase
\cite{Thakkar2020,Thakkar2024}.

In the weak laser-excitation regime, approximately independent
electron emission events follow a Poisson distribution.
At a mean occupancy of $\nu=0.003$ electrons per gate,
the one-electron probability is
$P_1=\nu e^{-\nu}=0.002991$, while the multiple-electron
probability is $P_{\geq2}=4.49\times10^{-6}$.
Thus, 99.85\% of occupied gates contain exactly one electron,
with only 4.49 multiple-electron gates per million.
The occupancy would be calibrated with the mask removed,
and all gates would be retained without individual
electron-number tagging.

For photon registration, we consider an electron-multiplying
CCD (EMCCD)~\cite{Daigle2009,Andor897} with
$5\,\mu\mathrm m$ projected pixels and
$15\times30\,\mu\mathrm m^2$ scoring strips.
With a design yield of 19 input photoelectrons per
full-energy impact, accounting for the multiplication
threshold, coincident photoelectrons and a background of
0.002 counts per pixel per gate, the predicted two-fringe
resolution rates are 12.9\% and 18.0\% at phases $0$ and
$\pi$, respectively, conditional on one incident electron
(Appendix~\ref{app:readout}).

Combining the single-electron occupancy and practical resolution rates gives 386 and 538 two-fringe-resolved exposures arising from single electrons per million source gates at phases \(0\) and \(\pi\), respectively (Table~\ref{tab:cl}). The 4.49 multiple-electron gates per million provide a conservative upper bound: even if every such gate satisfied the criterion, their contribution would be less than 1.2\% of the predicted single-electron resolved-frame rate at either phase. At 30 gates/s, the predicted rates correspond to approximately 42 and 58 resolved exposures per hour. Acquiring 250 such exposures in expectation at each phase requires 10.3 hours of live acquisition in total, excluding calibration~\cite{SM}.

Although finite photon yield and detector response limit
the resolution rate, these estimates show that
single-transit interference can be resolved in individual
exposures at appreciable rates within practical acquisition
times under the proposed operating conditions.

\smallskip

\textit{No-slit spatial-extent test.---}
To distinguish localization introduced by the detector from
the spatial extent of energy deposition by the electron
itself, we propose a calibration with the mask and phase
actuator removed. Flat-field measurements and focused-beam
references characterize screen inhomogeneity and the spatial
response~\cite{SM}. Two incident wavepacket widths would be
prepared by adjusting the electron optics at the same landing
energy and source preparation. The inferred individual
wavepacket widths require a reproducible transverse mode
rather than narrower packets with fluctuating centroids.
A calibrated propagation model, transverse profile and
coherence measurements~\cite{CoherenceMethod}, and bounds
on centroid fluctuations constrain this preparation~\cite{SM}.

For a frame with $N\geq2$ photon positions $x_i$, define
the mean squared separation over all distinct pairs,
\begin{equation}
D^2=\frac{2}{N(N-1)}\sum_{i<j}(x_i-x_j)^2 .
\label{eq:pairs}
\end{equation}
A common shift of all positions leaves $D^2$ unchanged.
The count threshold is prescribed before acquisition and
each eligible frame receives equal weight. For independent
photon positions, a spatially invariant response and negligible
background and clipping, the predicted difference between
prepared rms widths $\sigma_1$ and $\sigma_2$ is
\begin{equation}
\Delta\langle D^2\rangle=
\begin{cases}
0 & \text{localized deposition},\\
2(\sigma_2^2-\sigma_1^2) & \text{distributed deposition}.
\end{cases}
\label{eq:pairdifference}
\end{equation}
The common detector response cancels in this difference
(Appendix~\ref{app:readout}). For illustrative widths of 10 and
$20\,\mu\mathrm m$, the distributed benchmark gives an
increase of $600\,\mu\mathrm m^2$. With a $2.3\,\mu\mathrm m$
rms response, a practical camera simulation using 19 input
photoelectrons and blank subtraction gives changes of about
544 and $55\,\mu\mathrm m^2$ for distributed and localized
deposition, respectively~\cite{SM}. Pixel saturation, background
and count eligibility require calibration at the two settings.

In calibrating the spatial response for interference imaging,
this procedure also establishes an independent test of whether
the spatial extent of a single electron wavepacket is reflected
in its energy deposition during one transit.

\smallskip

\textit{Discussion.---}
The two measurements probe complementary spatial properties
of a single electron through its energy deposition.
Phase-controlled two-fringe imaging tests whether the coherent
structure of the incident current is retained in individual
energy-deposition events. The no-slit calibration provides
an independent test of whether the spatial extent of energy
deposition follows the prepared wavepacket width. Both
phase-specific scores should be applied to every exposure
at interleaved phase settings within the fixed observation
window. Phase dependence alone would not establish distributed
deposition, since localized landing positions also follow the
phase-dependent fluence.

For a localized impact to satisfy the two-fringe criterion,
at least two counts must register in a peak strip whose
nearest boundary is at least $7.5\,\mu\mathrm m$ from the
landing point. Spatial spreading, correlated light and
background can give such registrations. Focused-beam responses
weighted by the phase-dependent landing distribution, together
with blank and multiple-electron controls, would establish
the localized-impact reference. A statistically significant
excess of two-fringe-resolved exposures over this reference
that follows the prescribed phase would support distributed
deposition.

Whether the spatial structure of the incident wavepacket is
retained in deposited energy depends on the electron--detector
interaction. Preferential local excitation and nonlinear
signal conversion could produce a compact scintillation spot
even for a spatially extended incident wavepacket. The assumed
proportional energy-to-light conversion therefore requires
verification, including recovery of weak spatial signals
alongside stronger ones~\cite{SM}.

Positive results in both measurements exceeding their
respective localized-impact references would support the
WE picture of an electron whose spatial extent and coherent
structure are retained in individual energy-deposition events.
Null results, with wavepacket preparation, fringe contrast
and detector response independently verified, would constrain
the distributed-deposition benchmark at the achieved sensitivity
without negating interference in the incident current.
Understanding the microscopic energy transfer and signal
conversion, and distinguishing more general detector models,
remain subjects for further research.

\smallskip

\textit{Conclusion.---}
Coherent propagation of a single electron wavepacket through
both slits produces interference in the conserved Dirac current.
The spatial structure determined by the slit geometry and
relative phase survives integration over the full electron
passage.

We propose phase-controlled cathodoluminescence imaging to
test whether this single-transit interference structure is
retained in energy deposition. For $30\,\mathrm{keV}$ electrons
at a mean occupancy of 0.003 electrons per gate, the
distributed-deposition benchmark predicts 386 and 538
two-fringe-resolved exposures arising from single electrons
per million source gates at relative slit phases $0$ and
$\pi$, respectively. A complementary no-slit measurement
independently tests whether the deposition extent follows
the prepared wavepacket width.

Together, these measurements provide quantitative,
single-transit tests of the spatial extent and coherent
structure of the electron through its interaction with matter.
Experimental confirmation of both properties would support
the wave-entity picture of the electron.

\bibliography{DoubleSlit}
\clearpage
\appendix
\setcounter{secnumdepth}{1}
\renewcommand{\theequation}{\thesection\arabic{equation}}
\section{Incident spinor and forward propagation}
\label{app:prop}
We take $k_y=0$ in the transverse calculation, with the
suppressed $y$ factor normalized to unit integrated squared modulus.
The incident spectral spinor is
\begin{equation}
\begin{aligned}
\psi_{{\rm in},E}(x)&=
\frac{\mathcal A(E)N_E}{\sqrt{2\pi\hbar}}
\int_{-k}^k\frac{\dd k_x}{2\pi}\,
e^{\ii k_x x-\sigma_x^2 k_x^2}u_\uparrow(k_x,k_z),\\
u_\uparrow(k_x,k_z)&=\sqrt{\frac{E+mc^2}{2E}}
(1,0,\ell_E k_z,\ell_E k_x)^{\mathsf T}.
\end{aligned}
\label{eq:incident}
\end{equation}
Here $k=\sqrt{E^2-m^2c^4}/(\hbar c)$,
$k_z=\sqrt{k^2-k_x^2}$ and $\ell_E=\hbar c/(E+mc^2)$;
$\int\dd E\,|\mathcal A(E)|^2=1$.
For a free Dirac mode of energy $E$, the Hamiltonian and
positive-energy projector are
\begin{align}
H_0(k_x,k_z)&=\beta mc^2+\hbar c(\alpha_x k_x+\alpha_z k_z),\\
\Pi_E(k_x)&=\tfrac12(I_4+H_0/E),
\end{align}
where $\beta=\gamma^0$, $\alpha_i=\gamma^0\gamma^i$.
For $|k_x|\leq k$ the forward longitudinal velocity is
$v_z=\hbar c^2 k_z/E$.
The spinor in Eq.~\eqref{eq:incident} has unit norm and
$u_\uparrow^\dagger c\alpha_z u_\uparrow=v_z$.
Fourier orthogonality along $x$, and
$\int\dd\tau\,e^{\ii(E'-E)\tau/\hbar}
=2\pi\hbar\delta_{\rm D}(E'-E)$, give the incoming
number flux integrated over the aperture plane and time:
\begin{align}
&\int\dd E\,|\mathcal A(E)|^2 N_E^2
\int_{-k}^k\frac{\dd k_x}{2\pi}\,v_z e^{-2\sigma_x^2 k_x^2}=1,\\
&N_E^{-2}=\int_{-k}^k\frac{\dd k_x}{2\pi}\,v_z
e^{-2\sigma_x^2 k_x^2}.
\label{eq:normalization}
\end{align}
The normalization is per incident electron, not per transmitted
electron. The projected amplitudes are
\begin{equation}
\psi_\pm(x,L;E)=\int\dd x'\,K_E(x-x';L)\chi_{\pm,E}(x'),
\label{eq:prop}
\end{equation}
where the forward propagation kernel is
\begin{equation}
K_E(s;L)=\int_{-k}^{k}\frac{\dd k_x}{2\pi}\,
e^{\ii k_xs+\ii k_zL}\Pi_E(k_x).
\label{eq:kernel}
\end{equation}
This thin-mask treatment filters the incident spinor in
coordinate space before projecting onto propagating modes.
It does not calculate scattering or energy transfer at
the material edges. For small propagation angles one can
replace the projector and velocity by their on-axis
values; expanding $k_z\simeq k-k_x^2/(2k)$ gives the
paraxial propagator. In its far field, a uniformly illuminated
rectangular slit supplies the sinc factor and the displaced
center supplies the phase. In the narrowband limit, apart from
a common propagation phase,
\begin{equation}
\Psi_\pm\simeq B(\tau)\,
\operatorname{sinc}\!\left(\frac{\pi ax}{\lambda_0 L}\right)
e^{\mp\ii k_0xd/(2L)} ,
\label{eq:fraunspin}
\end{equation}
where $B(\tau)$ is the common spinor amplitude,
$\lambda_0=2\pi/k_0$.

\section{Integrated number and kinetic-energy flux}
\label{app:fluence}
In the free region, $\ii\hbar\partial_\tau\Psi_\delta$
satisfies the same Dirac equation as $\Psi_\delta$.
The mixed continuity equation therefore gives the real
energy flux
\begin{equation}
j_E^z=c\operatorname{Re}\!
[\Psi_\delta^\dagger\alpha_z(\ii\hbar\partial_\tau\Psi_\delta)].
\label{eq:energycurrent}
\end{equation}
With the spectral convention of Eq.~\eqref{eq:packet},
integration over $\tau$ pairs equal energies. In the number
flux $j_N^z=J^z/q_e$ this gives the integrand $f_E$ of
Eq.~\eqref{eq:spectral}, including the coherent cross term
between slit amplitudes at each energy. In the symmetrized
energy flux the spectral weight $(E+E')/2$ becomes $E$.
Subtracting the rest-energy flux $mc^2j_N^z$ yields
Eq.~\eqref{eq:kinetic}. Its difference from
$(E_0-mc^2)F_z$ is $\int\dd E\,(E-E_0)f_E$.
The numerical example uses the central energy only.

Let $b_\pm(q,E)=\Pi_E(q)\widetilde\chi_{\pm,E}(q)$ be the
projected slit Fourier amplitudes. Since
$\Pi_E c\alpha_z\Pi_E=v_z\Pi_E$, Parseval's identity gives
\begin{equation}
\begin{aligned}
T(\delta)=&\,2\pi\hbar\int\dd E\int_{-k}^{k}
\frac{\dd q}{2\pi}\,v_z\\
&\times\|b_+(q,E)+e^{\ii\delta(E)}b_-(q,E)\|^2 .
\end{aligned}
\label{eq:projectedflux}
\end{equation}
The common propagation phase cancels, hence $T$ is independent
of $L$. Before projection, the disjoint masked supports
make the cross current vanish pointwise at the aperture.
After projection the cross overlap need not vanish in this
weighted Fourier inner product. In the paraxial limit of
constant velocity and on-axis spinor, the Fourier integral
extends over the real line and Parseval recovers the
disjoint-support overlap. With the normalized paraxial
amplitude $g(u)=(2\pi\sigma_x^2)^{-1/4}e^{-u^2/(4\sigma_x^2)}$,
the phase-independent transmission is
\begin{equation}
T=\int\dd u\,|g(u)|^2[W_+(u)+W_-(u)]=0.387,
\label{eq:transmission}
\end{equation}
The Gaussian integral is
\begin{equation}
T=\operatorname{erf}\!\left(\frac{d+a}{2\sqrt 2\sigma_x}\right)
 -\operatorname{erf}\!\left(\frac{d-a}{2\sqrt 2\sigma_x}\right).
\end{equation}
It gives $0.386992917$; the forward-mode calculation at
the central energy gives $0.386983845$ at either phase
(difference below $3\times10^{-14}$ in the converged
quadratures, Ref.~\cite{SM}). This numerical equality
does not establish exact orthogonality after projection.

The Gaussian-weighted paraxial endpoint fluence used in
Figs.~\ref{fig:image} and \ref{fig:pass} is
\begin{equation}
\begin{aligned}
F_z(x;\delta)&=\frac{|\mathcal M(x;\delta)|^2}{\lambda L},\\
\mathcal M(x;\delta)&=\int\dd u\,g(u)[W_+(u)+e^{\ii\delta}W_-(u)]\\
&\quad\times e^{-2\pi\ii xu/(\lambda L)} .
\end{aligned}
\label{eq:gaussendpoint}
\end{equation}
Its full-plane integral is the transmission above. The
number and kinetic-energy fluences are determined for a
specified one-electron input by coherent Dirac propagation.
The assignment of this incident energy fluence to deposition
in one passage and the statistical law for registered counts
are additional hypotheses of the detector benchmark.
Outcome probabilities of a fixed quantum measurement
are linear in the preparation density operator; the
phenomenological joint law for the specified preparation
is not derived from that general rule.

\section{Registered counts and event-level inference}
\label{app:readout}
Let $\lambda_{jk}$ be the mean signal photoelectrons in
pixel $k$ of strip $j$, before thresholding. Using the
narrowband reduction in Eq.~\eqref{eq:kinetic}, the calculation
integrates the blurred number fluence along $x$ and the
normalized accepted light profile $g_y$ along $y$:
\begin{equation}
\lambda_{jk}=Y_{\rm in}\int_{\text{pixel }jk}\dd x\,\dd y\,
[G_{\rm CL}*F_z](x;\delta)g_y(y).
\label{eq:pixelmean}
\end{equation}
Here $Y_{\rm in}=19$ includes longitudinal acceptance; $g_y$
is a Gaussian of rms width $7\,\mu\mathrm m$, normalized
over the $30\,\mu\mathrm m$ strip length.
The multiplication amplitude in mean-gain units is
approximately gamma distributed with shape $n$ for $n$
input photoelectrons. At threshold $h=0.10$, its exceedance
probability is $a_n=e^{-h}\sum_{r=0}^{n-1}h^r/r!$.
Conditional on the specified distributed-deposition profile,
we model signal photoelectrons by independent Poisson
counts. With independent blank probability $b=0.002$,
the pixel click probability is
\begin{equation}
p_{jk}=b+(1-b)\sum_{n=1}^\infty
w_{\lambda_{jk}}(n)a_n .
\label{eq:pixel}
\end{equation}
This binary law includes coincident photoelectrons in one pixel,
but neglects analog noise smearing and subthreshold charge
combination with background. Calibration tests these
approximations. The probability generating function of
the strip count is
\begin{equation}
H_j(z)=\prod_{k=1}^{18}(1-p_{jk}+p_{jk}z).
\end{equation}
Define $W_j(m)=[z^m]H_j(z)$ and $R_j(m)=\sum_{l\geq m}W_j(l)$.
The practical rate follows by applying the same criterion
to these new strip distributions,
\begin{equation}
P_2^{\rm pr}=\sum_{n=0}^{16}W_V(n)
R_{P_1}(n+2)R_{P_2}(n+2).
\label{eq:practical}
\end{equation}
The input yield and threshold are thus applied before
computing joint registration, not as a multiplier on
the ideal resolution rate. These statistics describe the
detector response conditional on one incident electron;
the separate source-occupancy model converts this rate
to the single-electron contribution per source gate~\cite{SM}.

For the no-slit test the pair statistic in Eq.~\eqref{eq:pairs}
is twice the unbiased sample variance of independent
resolved positions. For an invariant response of rms width
$\sigma_{\rm CL}$, negligible background and clipping, and
incident rms width $\sigma_{\rm in}$,
\begin{equation}
\langle D^2\rangle=
\begin{cases}
2\sigma_{\rm CL}^2 & \text{localized deposition},\\
2(\sigma_{\rm in}^2+\sigma_{\rm CL}^2) &
\text{distributed deposition}.
\end{cases}
\label{eq:pairmeans}
\end{equation}
In the binary-pixel calculation,
use registered pixel centers instead. Let $I$ be the
indicator of the prescribed count eligibility (set
$I D^2=0$ in unscored frames); let $q_a$ and $d_a$ be the
eligibility probability and eligible mean $D^2$ for occupancy
class $a=0,1,m$ with occupancy probabilities $p_a$.
Subtract the matched blank contributions
to both gate averages to obtain
\begin{equation}
d_{\rm corr}=
\frac{\langle ID^2\rangle-p_0q_0d_0}
{\langle I\rangle-p_0q_0}
=\frac{p_1q_1d_1+p_mq_md_m}{p_1q_1+p_mq_m}.
\label{eq:blankcorr}
\end{equation}
This removes empty-gate contributions only. In-event background
and saturation remain in the localized reference; the multiple
class must be bounded or measured. The calibration and
acquisition procedures for both tests are detailed in Ref.~\cite{SM}.

\end{document}